%% file: article.tex
\documentclass[11pt,a4paper,onecolumn]{article}
\usepackage[T1]{fontenc}
\usepackage[utf8]{inputenc}
\usepackage{lmodern}
\usepackage{amsmath,amssymb,amsfonts}
\usepackage{mathtools}
\usepackage{graphicx}
\usepackage{booktabs}
\usepackage{caption}
\usepackage{float}
\usepackage{microtype}
\usepackage{geometry}
\usepackage[authoryear,round]{natbib}
\usepackage{xcolor}
\usepackage[hidelinks,breaklinks=true]{hyperref}
\usepackage{xurl}
\usepackage{pgfplots}
\pgfplotsset{compat=1.18}
\graphicspath{{./}}

\title{Risk-Aware Autonomous Inspection Planning for Offshore Wind Farms under Uncertain Wind-Dependent Energy Demand}
\author{Roya Khalili-Amirabadi\\
\small Department of Applied Mathematics, Ferdowsi University of Mashhad, Mashhad, Iran
\and Khatere Ghorbani-Moghadam\\
\small Mosaheb Institute of Mathematics, Kharazmi University, Tehran, Iran\\
\small Corresponding author: \href{mailto:k.ghorbani@khu.ac.ir}{k.ghorbani@khu.ac.ir}}
\date{}
\begin{document}
\maketitle
\begin{abstract}
This study considers selective priority-weighted inspection of offshore wind turbines by a single autonomous UAV under uncertain wind-dependent energy demand. Finite-sample wind-scenario screening is combined with feasible insertion and local route improvement, while an exact mixed-integer linear programming (MILP) reference supplies small-instance reward benchmarks under a count-based sampled exceedance constraint. In twelve six-turbine synthetic instances, the objective-aligned feasible VND achieved 99.23\% of the exact MILP mean priority reward. We further evaluated 45 synthetic instances with 12, 25, and 50 turbines, using 24 planning and 300 held-out wind scenarios per instance. Mean inspection priority increased from 45.93 to 47.51, from 76.50 to 77.69, and from 108.20 to 109.55, respectively, while held-out exceedance frequencies for the improved planner ranged from 0.69\% to 3.13\% and showed no uniform risk benefit. A physically dimensioned rotary-wing power calculation provides a model-form sensitivity check using illustrative parameters, not flight-data calibration. The contribution is a structured comparison of selective inspection reward, finite-sample energy screening, and held-out reliability, with explicit separation between exploratory percentile screening and count-based exact benchmarks. All numerical evidence is synthetic and does not establish field-operational safety.
\end{abstract}

\medskip

\section{Introduction}
\input{body.tex}

\end{document}

%% file: body.tex
Autonomous inspection is increasingly considered for geographically dispersed offshore energy assets. Inspection platforms combine propulsion and sensing hardware with route planning, embedded decision logic, and supervisory safety systems. Their autonomy, however, depends not only on collision avoidance but also on deciding which assets should be inspected when energy is insufficient for exhaustive coverage. The resulting planning problem has a direct connection to energy-constrained orienteering: each turbine carries a priority score, whereas every flight leg consumes a portion of a limited energy budget.

{Recent offshore inspection studies include vessel-routing methods based on clustering and evolutionary search \citep{peng2024}, vessel-assisted or vessel--UAV coordination \citep{huang2024,fontenla2025,ismail2025}, and learning-based UAV trajectory search \citep{xu2025}. UAV team-orienteering research also emphasizes selective mission service under operational constraints \citep{pedersen2025}, while recent differential-game work addresses coordinated offshore inspection trajectories \citep{liao2026}. These studies establish substantial prior work on offshore inspection routing, energy-aware planning, and multi-vehicle coordination. The narrower question addressed here is whether a transparent mission-level selector can trade inspection priority against wind-dependent energy exposure while retaining explicitly defined small-instance exact benchmarks. The output is a supervisory route and target subset, not a replacement for lower-level collision avoidance or flight control.}

{The contributions are threefold. First, we specify an explicitly defined, priority-weighted single-sortie routing problem with directional wind uncertainty and finite-sample energy screening. Second, we compare feasible constructive and local-improvement heuristics with exact mixed-integer linear programming (MILP) references on small instances and with larger synthetic instances where exact optimization is not claimed. Third, we report held-out energy exceedance, upper-tail excess, inspection priority, coverage, and statistical uncertainty rather than only route length. We explicitly distinguish the linearly interpolated 90th-percentile screen used in the exploratory experiments from the count-based sampled exceedance constraint used in the exact and objective-aligned benchmarks. Neither finite-sample device is presented as a distribution-free operational safety guarantee. The empirical evidence remains synthetic; no real-farm measurements or hardware-in-the-loop validation are available.}

\section{Model Formulation and Optimization Methods}
This section defines the inspection mission, the uncertain energy model, and the decision criteria before presenting the solution procedures. We first describe the selection-and-routing problem and its scenario-dependent feasibility requirements; we then detail the constructive, local-improvement, and reference optimization methods used throughout the study.

\subsection{Problem formulation}
{We formalize the sortie geometry first, then specify energy consumption and scenario-based admissibility.}
\subsubsection{Autonomous inspection mission}
{The basic routing variables identify which assets are visited and in what order.}
Consider a drone deployed from a fixed offshore charging or launch station, represented by vertex $0$, to inspect a subset of $n$ turbines in $V=\{1,\ldots,n\}$. Each turbine $i$ has known planar location $p_i\in\mathbb{R}^2$ and inspection priority $r_i>0$. Priorities may eventually be derived from condition monitoring, time since last inspection, or a human-approved risk ranking; here they are synthetic weights rather than calibrated failure probabilities. The drone departs once, inspects selected assets, and returns to its launch station. The visit sequence $\pi=(\pi_1,\ldots,\pi_k)$ contains no duplicate turbine. This simplification isolates the trade-off between selection, ordering and wind-dependent resource usage. {Heterogeneous service demand would replace $k e_{\mathrm{insp}}$ with $\sum_{i\in\pi}e_i^{\mathrm{insp}}$; no heterogeneous-service results are claimed here.}

\subsubsection{Direction-dependent energy surrogate}
{We next translate each selected flight leg into a wind-dependent energy estimate.}
Let $d_{ij}=\|p_j-p_i\|_2$ and $u_{ij}=(p_j-p_i)/d_{ij}$ for a nonzero leg. Wind scenario $\omega$ has horizontal direction-and-magnitude vector $w_\omega$. The surrogate energy for leg $(i,j)$ is
\begin{equation}
 e_{ij}(\omega)=d_{ij}\left[1+\alpha\max\{0,-u_{ij}^{\top}w_\omega\}\right],\qquad \alpha=0.24.
\label{eq:leg}
\end{equation}
{The coefficient $\alpha$ is an assumed normalized sensitivity, not a fitted physical constant; dimensional consistency requires interpreting $w_\omega$ in the specified normalized wind units.} The model penalizes headwind alignment; it does not attempt to predict electric power from rotor aerodynamics or vehicle-specific speed controllers. The nominal $\alpha=0.24$ defines a moderate directional penalty on normalized wind exposure; it is a controlled benchmark choice, not a parameter estimated from flight data. The fixed $e_{\mathrm{insp}}=0.48$ represents a small per-stop sensing/hover allowance in the same normalized units, and is not a measured inspection-power integral. Their values affect which routes meet $B=20$; accordingly, the results apply to this normalization and the $\alpha$ sensitivity reported in the subsection on scalability and physical-model sensitivity. Units are normalized energy units. With uniform inspection overhead $e_{\mathrm{insp}}=0.48$ units per visited turbine, total sortie energy is
\begin{equation}
 E(\pi,\omega)=\sum_{j=0}^{k}e_{\pi_j\pi_{j+1}}(\omega)+k e_{\mathrm{insp}},
\quad \pi_0=\pi_{k+1}=0.
\label{eq:energy}
\end{equation}
For $k=0$, energy is zero. The mission's collected priority is
\begin{equation}
 R(\pi)=\sum_{i\in\pi}r_i.
\label{eq:reward}
\end{equation}
In particular, $R$ represents a ranking-weighted inspection benefit and should not be interpreted as actual avoided downtime.

\subsubsection{Scenario-risk formulation}
{The route is then screened against sampled wind uncertainty and assigned a priority--energy score.}
{An operational energy limit $B=20$ represents a reserved mission budget. In the exploratory heuristic experiments, we use a finite sample $\Omega$ of wind scenarios and require
\begin{equation}
 \widehat{Q}_{0.90}\big(E(\pi,\omega):\omega\in\Omega\big)\le B,
\label{eq:quantile}
\end{equation}
where $\widehat Q_{0.90}$ is the linearly interpolated empirical 90th percentile (evaluated at rank $1+0.90(|\Omega|-1)$ in the ordered scenario energies). For small samples, this interpolated percentile rule is not identical to allowing at most $\lfloor0.1|\Omega|\rfloor$ sampled exceedances. For example, with $B=20$ and eight ordered scenario energies $(17,18,18.5,19,19,19.2,19.5,21)$, linear interpolation gives $\widehat Q_{0.90}=19.95\leq20$, whereas the count rule admits $\lfloor0.1\times8\rfloor=0$ exceedances and rejects the route because one scenario uses 21 units. This illustrative vector is not an experimental observation. The exact and objective-aligned benchmarks below therefore use an explicit exceedance-count constraint and are reported separately. For exploratory route selection we additionally penalize expected energy and expected overrun:}
\begin{equation}
 F(\pi)=R(\pi)-\lambda\overline{E}(\pi)
 -\rho\frac{1}{|\Omega|}\sum_{\omega\in\Omega}(E(\pi,\omega)-B)_+,
\label{eq:score}
\end{equation}
{with $\lambda=0.15$, $\rho=0.9$ and $(x)_+=\max\{0,x\}$. This is a quantile-screened expected-excess objective, not a formal CVaR program and not a probability guarantee for an unknown wind distribution. Equation~(\ref{eq:quantile}) screens candidate routes while Eq.~(\ref{eq:score}) ranks admissible exploratory candidates. The later count-based formulation is a different finite-sample approximation; numerical results from the two screening definitions are not pooled.}

A binary routing formulation could introduce $x_{ij}$ for edges and $y_i$ for inspection selections, impose degree-balance and subtour-elimination constraints, and couple each sampled energy expression to a common sortie budget. Because the objective is selective rather than mandatory inspection, $y_i$ is optional. Here we solve the problem by a deterministic construction heuristic instead of claiming global optimality.

\subsection{Optimization algorithms and experimental protocol}
{We now describe how admissible routes are constructed, improved, and evaluated.}
\subsubsection{Scenario-screened insertion}
{The constructive search adds assets only when the scenario screen permits the new route.}
{We start from an empty sortie. At every iteration, each currently unvisited turbine and each insertion position are examined. An insertion that violates Eq.~(\ref{eq:quantile}) is rejected. Among admissible candidates, the algorithm selects the highest positive marginal score per additional mean energy; the denominator is lower-bounded by 0.2 to stabilize the ratio. This procedure stops when no positive admissible insertion remains. It then performs up to three passes of segment reversal (2-opt style). Every proposed reversal is re-screened for the policy-specific feasibility condition before acceptance, and it is retained only when it improves the corresponding objective. Thus the reported final exploratory routes satisfy the same screen used during construction. This computational check is not a substitute for a real flight-controller safety layer.}

\noindent\textbf{Local-search budget and stopping criterion.} The cap of three 2-opt-style passes bounds repeated neighborhood scans and keeps the constructive stage computationally limited; it is a pragmatic runtime cap, not a convergence proof or an empirically optimized threshold. A pass ends after its candidate moves have been considered, and the search stops when no admissible strictly improving move remains or the pass cap is reached. In the separate expanded exploratory experiment, the VND stage uses one improvement pass, as stated below; this is distinct from the three-pass reversal cap of the constructor. Feasibility is rechecked after each accepted change. Held-out wind realizations are reserved for evaluation and do not enter move acceptance or stopping decisions. The selection history of these pass limits relative to any review of held-out summaries is not documented, so the results should not be interpreted as arising from a prospectively fixed tuning protocol.

\subsubsection{Comparison policies}
{Two calm-weather ablations isolate the contribution of scenario-aware screening.}
Two controlled alternatives use the same insertion search space and route-improvement operation but screen candidates against $E(\pi,0)\le B$, which assumes calm weather. The \emph{reward} baseline uses $R(\pi)$ as its selection score. The \emph{distance} baseline uses $R(\pi)-0.30\overline E(\pi)$ to mildly discourage high-energy routes. These labels describe explicit ablations of the current heuristic; they are not representations of the state of the art in offshore UAV trajectory planning.

\subsubsection{Illustrative operational information flow}\label{sec:operational-interface}
In a possible supervisory implementation, an upstream forecast service would provide time-stamped wind ensembles over the intended sortie horizon; a maintenance or condition-monitoring system would provide turbine priorities and service requirements; and the planner would return an ordered target subset, predicted energy-use scenarios, and a planned return to the launch station. Before execution, a mission supervisor would verify forecast freshness, battery state and reserve, mission permissions, and vehicle limits. A separate lower-level UAV safety controller would remain responsible for tracking, geofencing, collision avoidance, emergency return, and abort/landing decisions. Updated forecasts or priority information could trigger a new supervisory planning cycle, but the current simulations optimize a single sortie and do not implement an online forecast interface, onboard re-planning, or low-level control. Feasibility under the stylized energy screen must not be mistaken for certified flight safety.

\subsubsection{Synthetic Experimental Design}
{Independent synthetic geometries and held-out wind draws separate planning from assessment.}
{The benchmark comprises 12 independent synthetic instances, each containing 12 turbines and one fixed launch point. Turbine coordinates and independent inspection priorities are generated from explicitly seeded uniform distributions; four priorities per instance are upweighted. Planning uses 12 wind scenarios with random direction and normalized magnitudes uniformly in $[0.4,1]$. Evaluation uses 150 new, independently sampled wind realizations per instance, with separate planning and evaluation random-number streams. 
	The synthetic benchmark uses explicitly defined scenario counts, independent planning and evaluation wind samples, and fixed experimental parameters. The resulting comparisons are evaluated at the independent-instance level. Each policy is evaluated on 1,800 held-out instance--wind combinations, but inferential summaries treat the geographic instance as the replication unit rather than treating all wind draws as independent experiments. All experiments use the same nominal normalized budget $B=20$ and a single UAV sortie.}

\begin{table}[!htbp]
\captionsetup{justification=centering,singlelinecheck=false}
\caption{Synthetic Experiment Settings}\label{tab:settings}
\centering\footnotesize\setlength{\tabcolsep}{4pt}
\begin{tabular}{lll}\toprule
Parameter & Value & Meaning \\\midrule
$|V|$ & 12 & Turbines per instance \\
Instances & 12 & Independent geography and priority realizations \\
$|\Omega|$ & 12 & In-sample wind scenarios per instance \\
Test scenarios & 150 & Out-of-sample winds per instance \\
$B$ & 20 & Normalized energy limit \\
$\alpha$ & 0.24 & Headwind energy coefficient \\
$e_s$ & 0.48 & Energy per completed inspection \\
Quantile & 0.90 & In-sample energy screening \\
$\lambda,\rho$ & 0.15, 0.90 & Proposed score penalties \\\bottomrule
\end{tabular}
\end{table}

\subsubsection{Scope of comparisons across experimental designs}\label{sec:design-scope}
The 12-instance exploratory test, eight-instance expanded five-policy test, eight-instance matched-exact test, 12-instance objective-aligned exact test, and 45-instance scale study use different numbers of turbines, planning scenarios, and held-out winds. Their summary values are therefore not pooled into a single performance estimate. Within the exploratory comparisons, the reported score may combine priority and energy penalties, whereas the objective-aligned exact benchmark compares methods on the common \emph{priority-reward} objective under the same count-based sampled feasibility condition. Within the larger-instance experiment, greedy insertion and feasible local improvement also share priority reward as their comparison objective, without a claim of exact optimality. Statements comparing numerical results across these distinct designs are descriptive rather than matched objective-controlled comparisons.

\section{Computational Experiments and Results}
This section examines the proposed methods using controlled synthetic experiments. We begin with the basic trade-off between inspection priority and energy reliability, then extend the comparison to matched exact benchmarks, statistical uncertainty, larger instances, and sensitivity to an alternative propulsion-power formulation.

\subsection{Initial computational comparisons}
{We first contrast inspection benefit with observed energy-budget exceedance.}
\subsubsection{Inspection benefit versus energy robustness}
{The following comparison quantifies the reward sacrificed for lower observed exceedance.}
{Table~\ref{tab:results} reports instance-averaged outcomes.} Under this synthetic geometry, both calm-wind baselines visit eight turbines per instance on average and collect identical mean reward, although their wind-dependent energy behavior differs owing to different route orderings. Their violation rates exceed 40\% and 59\%, respectively, illustrating that satisfying a calm-weather energy limit does not imply robustness against headwind uncertainty. By contrast, the scenario-screened policy lowers the observed violation rate to 1.7\%, at a reduction of approximately 6.2\% in priority-weighted reward relative to the reward baseline. The lower violation rate is a descriptive out-of-sample result, not a finite-sample statistical guarantee.

\begin{table}[!htbp]
\captionsetup{justification=centering,singlelinecheck=false}
\caption{Out-of-sample evaluation; means across 12 synthetic instances}\label{tab:results}
\centering\footnotesize\setlength{\tabcolsep}{4pt}
\begin{tabular}{lrrrrr}\toprule
Policy & Inspected & Priority score & Mean energy & $\Pr(E>B)$ & Tail excess \\\midrule
Distance-aware & 8.00 & 61.04 & 19.72 & 0.442 & 0.522 \\
Reward-oriented & 8.00 & 61.04 & 20.00 & 0.599 & 0.712 \\
Scenario risk-aware & 7.33 & 57.24 & 18.69 & 0.017 & 0.023 \\\bottomrule
\end{tabular}
\end{table}

{The tail-excess metric is the mean of the largest $\lceil0.1N_{\rm test}\rceil$ values of the nonnegative loss $(E-B)_+$ for each instance; zeros are retained when fewer than 10\% of test winds exceed the budget. It is therefore an upper-decile mean of excess loss, not the conditional mean excess given $E>B$. Values in Table~\ref{tab:results} are rounded numerical summaries of the synthetic experiments and should not be generalized beyond the disclosed surrogate and test distribution.}

\subsubsection{Interpretation and limits of the comparison}
{We distinguish benchmark observations from claims about operational reliability.}
{Under the specified synthetic test distribution, the scenario-screened policy visits about two-thirds of one fewer turbine per instance on average and exhibits a much lower observed budget-exceedance frequency than the calm-wind ablations. This is an empirical association within the benchmark, not evidence of a guaranteed operational failure reduction. Forced-return behavior is not simulated. The baseline comparison is intentionally asymmetric because the ablations have no wind-aware feasibility screen; consequently, it is best interpreted as a stress contrast rather than a state-of-the-art algorithm ranking. Stronger validation requires objective-matched optimization baselines, calibrated stochastic wind forecasts, and operational energy data.}

A reader should distinguish three levels of evidence. The optimization and reported numerical averages are derived from the synthetic experiments described above. The assumed priorities, wind and energy coefficients are synthetic. Deployment feasibility---including GNSS reliability, wave-induced recovery uncertainty, obstacle avoidance, actual reserve rules and battery aging---has not been tested. Accordingly, the article demonstrates a planning mechanism, not an operationally validated autonomous system.

\subsection{Extended comparisons and statistical uncertainty}
{Additional ablations and instance-level resampling test the robustness of the initial pattern.}
\subsubsection{Additional baselines and variable-neighborhood refinement}
{The expanded benchmark separates strict sampled screening from feasible route refinement.}
{To reduce dependence on comparisons against only calm-weather ablations, we conducted a separate, smaller five-policy experiment. A \emph{sample worst-case} constructive baseline accepts an insertion only if every planning wind scenario is within budget; it is therefore robust only to the finite sampled set. The fifth method, \emph{risk+VND}, starts from the risk-aware insertion result and applies feasible best-improvement variable-neighborhood descent with deletion, insertion, one-for-one replacement, relocation, and segment reversal. Every accepted move must improve Eq.~(\ref{eq:score}) and satisfy Eq.~(\ref{eq:quantile}); the shared constructor also re-screens accepted 2-opt reversals. One VND improvement pass is used in this exploratory run. The experimental configuration, including the instance seeds, is described below.}

{The expanded experiment uses eight independently generated instances (seeds 1900--1907), eight planning-wind scenarios per instance, and 120 held-out evaluation winds per instance. These settings differ from the 12-instance, 12-scenario exploratory benchmark above, so Tables~\ref{tab:results} and~\ref{tab:extended} are not pooled. All five methods share each instance and evaluation wind set. The reported non-runtime metrics are calculated under the experimental settings and feasibility checks described above. Runtime remains machine- and load-dependent and is not used for an algorithmic speed claim. The reported risk-aware and risk+VND routes satisfy their stated in-sample percentile feasibility screen.}

\begin{table}[!htbp]
\captionsetup{justification=centering,singlelinecheck=false}
\caption{Extended exploratory comparison: means across eight synthetic instances; 120 unseen wind draws per instance}\label{tab:extended}
\centering\footnotesize\setlength{\tabcolsep}{4pt}
\begin{tabular}{lrrrrr}\toprule
Planning policy & Inspected & Priority score & Mean energy & Exceedance rate & Tail excess \\\midrule
Distance-aware & 8.000 & 60.686 & 19.708 & 0.5240 & 0.5794 \\
Reward-oriented & 8.000 & 60.686 & 19.916 & 0.5781 & 0.6825 \\
Scenario risk-aware & 7.250 & 57.875 & 18.469 & 0.0042 & 0.0020 \\
Sample worst-case & 6.625 & 57.648 & 19.404 & 0.0594 & 0.0508 \\
Scenario risk-aware + VND & 7.375 & 58.522 & 18.606 & 0.0052 & 0.0021 \\\bottomrule
\end{tabular}
\end{table}

\noindent\textbf{Names and aggregation.} The five methods in Table~\ref{tab:extended}, Figure~\ref{fig:comparison}, and the accompanying discussion are named \emph{Distance-aware}, \emph{Reward-oriented}, \emph{Scenario risk-aware}, \emph{Sample worst-case}, and \emph{Scenario risk-aware + VND}. For each independent geographic instance, held-out exceedance frequency is first calculated as the fraction of its 120 evaluation winds whose route energy exceeds the budget. Table and plot point estimates are the arithmetic means of these eight instance-level frequencies; because every instance uses exactly 120 winds, this mean equals the numerical pooled draw frequency, but the unit of replication for uncertainty analysis is the geographic instance, not an individual wind draw.

\subsubsection{Paired bootstrap uncertainty and trade-offs}
{Paired resampling quantifies uncertainty without treating winds from one route as independent instances.}
For each metric, we bootstrap \emph{instances}, not individual wind draws, because the 120 evaluation draws for a given route share the same chosen tour. We resample the eight instance indices with replacement 5,000 times, using a fixed random seed, and report percentile intervals. Comparisons are paired by instance, reducing artificial variability due to geometry and priorities. These exploratory intervals should not be read as confirmatory hypothesis tests: eight instances do not support tight generalization.

\begin{table}[!htbp]
\captionsetup{justification=centering,singlelinecheck=false}
\caption{Exploratory paired differences: risk+VND minus comparator, with 95\% instance-bootstrap percentile intervals}\label{tab:paired}
\centering\footnotesize\setlength{\tabcolsep}{4pt}
\begin{tabular}{llrr}\toprule
Comparator & Outcome & Mean difference & 95\% bootstrap interval \\\midrule
Scenario risk-aware & Priority score & $+0.647$ & $[0.000,\;1.816]$ \\
Scenario risk-aware & Exceedance frequency & $+0.0010$ & $[0.0000,\;0.0031]$ \\
Sample worst-case & Priority score & $+0.874$ & $[-1.976,\;4.461]$ \\
Sample worst-case & Exceedance frequency & $-0.0542$ & $[-0.1177,\;-0.0073]$ \\
Reward-oriented & Priority score & $-2.164$ & $[-3.850,\;-0.729]$ \\
Reward-oriented & Exceedance frequency & $-0.5729$ & $[-0.8646,\;-0.2812]$ \\\bottomrule
\end{tabular}
\end{table}

\begin{figure}[!htbp]
\centering\includegraphics[width=.82\linewidth]{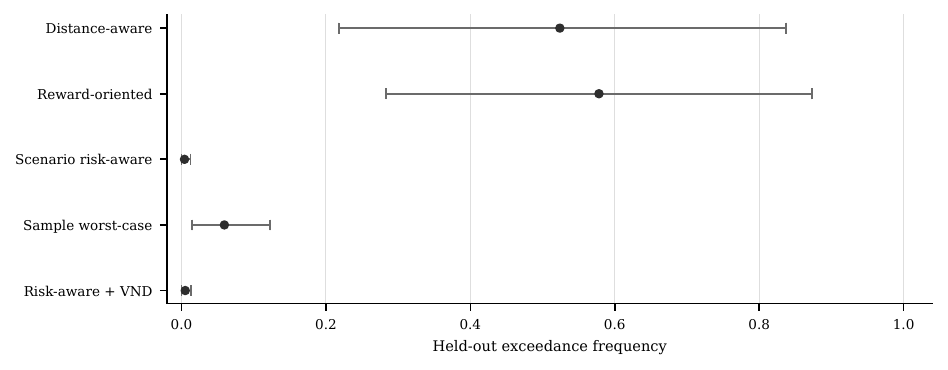}
\captionsetup{justification=centering,singlelinecheck=false}
\caption{Exploratory out-of-sample exceedance frequency across eight independent synthetic instances. Points denote the mean; horizontal whiskers denote the 95\% instance-bootstrap percentile interval (5,000 resamples), not uncertainty calculated by treating test winds as independent routes. The estimates summarize the held-out outcomes of the five-policy experiment.}\label{fig:comparison}
\end{figure}

The additional local search gains approximately 0.65 priority units relative to the initial risk-aware method on these eight instances; its paired interval includes zero. Its estimated out-of-sample exceedance rate rises slightly, from 0.42\% to 0.52\%, an absolute difference of 0.10 percentage points. The sampled worst-case baseline does not dominate on unseen draws, because it only guards against the \emph{observed} eight planning scenarios; directions absent from that small set may be adverse. This illustrates a scenario-sampling effect, not a paradox about truly robust optimization. Figure~\ref{fig:comparison} shows the corresponding point estimates.

\subsubsection{Model validity and next-step protocol}
{We identify which missing physical and experimental checks limit external validity.}
The five-method comparison does not establish superiority over exact optimization, strong adaptive-large-neighborhood-search methods, or a learned autonomy stack. The energy function ignores acceleration, maneuvering, loitering in gusts, battery state of health and return-to-home dynamics. A credible next-stage validation would (i) calibrate propulsion demand using manufacturer or measured flight logs; (ii) compare against a mixed-integer orienteering benchmark on small instances with reported optimality gaps; (iii) increase instance replication and weather scenarios while locking hyperparameters before testing; and (iv) test safety reserves and online replanning in a hardware-in-the-loop setting. The main scientific result of the current study remains a transparent \emph{synthetic} energy-risk/inspection-benefit trade-off, not a field-validated autonomous vehicle controller.

\subsection{Exact optimization benchmark}
{A small-instance mixed-integer reference exposes the gap between heuristic and exact selection.}
\subsubsection{An empirical chance-constrained mixed-integer model}
{The reference model encodes route continuity and sampled energy exceedance explicitly.}
To distinguish heuristic search quality from the energy-reliability trade-off, we conducted a new matched small-instance experiment with an exact mixed-integer linear programming (MILP) benchmark. All three methods use identical locations, weights, wind realizations, and mission budgets. Let $N=V\cup\{0\}$ denote the full set of vertices, including the launch station. Let $x_{ij}$ be a binary arc-selection variable ($i,j\in N$, $i\ne j$), $y_i$ a binary turbine-selection variable, $u_i$ an order variable, and $z_s$ a binary indicator authorizing energy-budget exceedance in planning scenario $s$. Unless otherwise specified, sums over arc indices include all admissible vertices in $N$. The optimization problem is
\begin{equation}
\label{eq:exactobj}
\max_{x,y,u,z}\quad \sum_{i=1}^{n} r_i y_i
\end{equation}
subject to
\begin{align}
\sum_{s=1}^{m} z_s &\le \lfloor 0.10m\rfloor,\notag\\
\sum_{j\ne i}x_{ij} = \sum_{j\ne i}x_{ji} &= y_i \qquad(i\in V),\\
\sum_{j\in V}x_{0j} &= \sum_{i\in V}x_{i0}\le 1,\\
u_i-u_j+n x_{ij} &\le n-1 \qquad(i,j\in V,i\ne j),\\
y_i\le u_i &\le ny_i \qquad(i\in V),\\
\sum_{i\ne j} e_{ij}(s)x_{ij}+e_{\mathrm{insp}}\sum_{i\in V}y_i
&\le B+M_s z_s \qquad(s=1,\ldots,m).
\label{eq:exactcons}
\end{align}
{The visit-order constraints eliminate disconnected subtours. For each scenario, the solver uses the valid data-dependent bound $M_s=\max\{0,(n+1)\max_{i\ne j}e_{ij}(s)+n e_{\mathrm{insp}}-B\}$ in place of an arbitrary large constant. Every feasible route contains at most $n+1$ arcs and $n$ service operations; hence this conservative bound relaxes the scenario row when $z_s=1$. The MILP maximizes collected priority and therefore gives an objective upper benchmark for tours feasible under the \emph{count-based} sampled exceedance constraint; it does not minimize risk or guarantee superior held-out performance. Different solver-equivalent optimal routes can exhibit different held-out exceedance: the data-dependent bounds preserve the exact optimal reward but may change the solver-selected tour. With ten planning winds, at most one sampled exceedance is allowed. This definition is deliberately distinct from the linearly interpolated percentile screen in Eq.~(\ref{eq:quantile}). The MILP is solved using HiGHS through SciPy; solver termination status and relative optimality gap are used to assess the solution quality.}

\subsubsection{Corrected feasible local search and protocol}
{We compare the solver with local search under explicit final feasibility checks.}
The corrected \emph{feasible VND} implementation checks the discrete exceedance-count constraint \emph{after every} candidate removal, insertion, replacement, relocation or reversal, including the final constructed tour. Only admissible strictly improving moves are accepted; up to two improvement iterations are used in the present small-instance benchmark. The objective for both constructive heuristics remains Eq.~(\ref{eq:score}), whereas the MILP maximizes priority alone. This objective mismatch is reported explicitly: the exact method benchmarks achievable reward, not global optimality of the penalized heuristic objective. All three plans pass the same in-sample exceedance-count test.\\
Eight independently seeded instances each contain six turbines, ten planning wind draws and 200 fresh evaluation draws, for 1,600 out-of-sample draws per policy. The scenarios are shared across policies within each instance, and bootstrap intervals resample entire instances, never individual winds as if independent plans. Parameters are set before evaluation. Results belong to this separate small-instance design, not to the earlier 12-turbine exploratory experiment. All scenarios and risk scores are synthetic and the directional energy surrogate is unchanged.
\begin{table}[!htbp]
\captionsetup{justification=centering,singlelinecheck=false}
\caption{Matched six-turbine synthetic benchmark: means across eight instances, 200 unseen winds per instance}\label{tab:exact}
\centering\footnotesize\setlength{\tabcolsep}{2pt}
\begin{tabular}{lrrrrr}\toprule
Method & Inspected & Priority score & Mean energy & Test exceedance rate & Tail excess \\\midrule
Risk-aware greedy & 5.000 & 41.811 & 18.181 & 0.0000 & 0.0000 \\
Feasible VND & 5.000 & 42.298 & 18.527 & 0.0025 & 0.0014 \\
Exact MILP (sampled constraint) & 4.875 & 42.505 & 18.974 & 0.0438 & 0.0505 \\\bottomrule
\end{tabular}
\end{table}
All eight MILP runs returned optimal termination with zero reported relative optimality gap to the requested solver tolerance. Feasible VND obtained 99.51\% of the MILP's mean optimal \emph{sampled-priority} score (ratio of aggregate means), compared with 98.37\% for greedy; this is not a bound on real-world optimality. MILP's mean test exceedance frequency was 4.38\%, versus 0.25\% for feasible VND and 0\% for greedy. A larger test exceedance frequency for MILP is entirely compatible with its objective and sampled chance-constraint allowance; it is not evidence that mixed-integer optimization intrinsically yields unsafe plans. The eight-instance paired bootstrap mean difference (VND minus greedy) in priority was $+0.487$ with percentile 95\% interval $[0,1.461]$, while VND minus MILP was $-0.207$ with interval $[-0.496,0]$. The intervals are descriptive and the small number of geographic realizations precludes strong claims about generalization.
\subsubsection{Interpretation and reproducibility limits}
{The first exact comparison is informative but not yet matched in scalar objective.}
{The matched exact benchmark closes one methodological gap by comparing heuristic reward with a solver-certified small-instance upper benchmark under a common count-based empirical constraint. Its risk comparison is nevertheless confounded by different scalar objectives: the heuristic optimizes the energy-penalized score in Eq.~(\ref{eq:score}), whereas the MILP maximizes priority. This experiment is therefore retained as an exploratory trade-off analysis rather than an algorithm-ranking result. The objective-aligned benchmark below removes this mismatch. The numerical comparison is summarized in Table~\ref{tab:exact} under the stated experimental protocol. Operational conclusions still require calibrated propulsion and weather models, battery reserves, and physical validation.}
\subsection{Objective-aligned benchmark}
{We therefore rerun the small-instance comparison with a common priority objective.}
{Because the preceding exact comparison uses different scalar objectives, we perform a separate objective-aligned benchmark. The MILP, greedy method, and feasible VND all use collected priority $\sum_i r_i y_i$ as the acceptance objective and share the count-based constraint $\sum_{s=1}^{10}z_s\leq1$. The greedy constructor chooses among feasible positive-reward insertions by reward gained per additional mean energy, while VND accepts only feasible moves that strictly increase reward; thus both are heuristics for the same reward objective rather than exact optimizers. The MILP formulation is unchanged. Every reported route passes a final in-sample feasibility assertion. Twelve independently generated six-turbine instances use ten planning winds and 200 independently generated held-out winds each. This design is analyzed separately from the exploratory experiments.}

\begin{table}[!htbp]
\captionsetup{justification=centering,singlelinecheck=false}
\caption{Objective-aligned six-turbine comparison (12 instances, 200 unseen winds per instance)}\label{tab:aligned}
\centering\footnotesize\setlength{\tabcolsep}{4pt}
\begin{tabular}{lrrrr}\toprule
Method & Mean priority reward & Mean test energy & Test exceedance & Mean runtime (s) \\\midrule
Greedy insertion & 42.557 & 18.236 & 0.0033 & 0.0023 \\
Feasible VND & 43.268 & 18.671 & 0.0275 & 0.0031 \\
Exact MILP & 43.604 & 19.063 & 0.0350 & 0.3064 \\\bottomrule
\end{tabular}
\end{table}
{All twelve MILP solves reached solver-reported optimality within the specified 5-second per-instance limit. The ratio of mean VND reward to mean exact-MILP reward is 99.23\%, compared with 97.60\% for greedy insertion. For each instance $i$, define $g_i=100(R_i^{\mathrm{MILP}}-R_i^{\mathrm{VND}})/R_i^{\mathrm{MILP}}$. Across the 12 archived instances, the mean gap is $0.86\%$, the maximum is $5.75\%$, and the median is zero; nine instances have zero gap within numerical tolerance. Thus the aggregate 99.23\% ratio does not imply a uniform approximation guarantee. The paired instance-bootstrap mean reward difference (VND minus MILP) is $-0.337$ with an approximate 95\% percentile interval $[-0.790,0]$; VND minus greedy is $+0.711$ with interval $[0,1.747]$. Held-out exceedance rates are 2.75\% for VND and 3.50\% for MILP, but the paired instance-level difference interval $[-0.066,0.051]$ includes zero. The supported conclusion is therefore near-optimal sampled reward on these small synthetic instances, not statistically established out-of-sample risk superiority. Runtimes in Table~\ref{tab:aligned} are implementation- and hardware-specific descriptive values. Table~\ref{tab:aligned} summarizes the results of this common-objective comparison.}
\subsection{Scalability and physical-model sensitivity}\label{sec:scale}
{We next examine larger instances and stress the assumed energy response to wind.}
\subsubsection{Larger priority-routing instances}
\begin{figure}[!htbp]
\centering
\includegraphics[width=.93\linewidth]{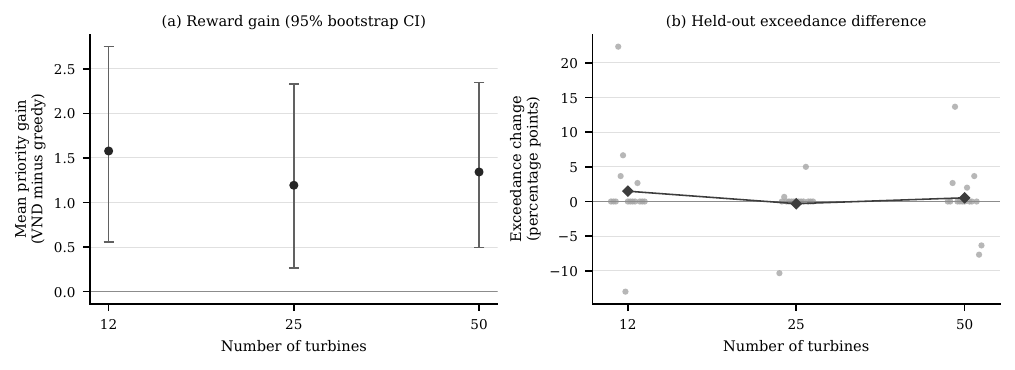}
\captionsetup{justification=centering,singlelinecheck=false}
\caption{Paired synthetic diagnostics from the 45-instance scale benchmark: (a) mean VND-minus-greedy priority gain with 95\% instance-bootstrap percentile intervals (vertical whiskers; $15$ paired instances per size); (b) within-instance held-out exceedance change in percentage points (VND minus greedy). Positive reward gains do not imply uniform risk reduction. The diagnostics are based on paired instance-level outcomes from the scale benchmark.}\label{fig:diagnostics}
\end{figure}

{Paired large-instance outcomes show whether local improvement remains beneficial as routing size grows.}
{To test whether the comparison is confined to six-turbine problems, an independent experiment generated fifteen instances at each of $n=12,25,50$ turbines (45 instances total). Each instance used 24 independent planning winds and 300 held-out evaluation winds. This produces 13,500 instance--wind evaluations per method, but the 300 winds within an instance share one selected route and are not treated as 300 independent route replicates. Coordinates, priorities, and weather scenarios are independently seeded by geometry. The normalized planning budget is $B=20$, and every candidate route is checked against the count allowance $\lfloor0.1\times24\rfloor=2$. Greedy insertion is compared with feasible local improvement using insertions, replacements, and energy-reducing segment reversals; every accepted modification is rechecked for feasibility. No optimality claim is made at these sizes.}
\begin{table}[!htbp]
\captionsetup{justification=centering,singlelinecheck=false}
\caption{Larger synthetic experiments (15 instances per size; 300 unseen winds per instance)}\label{tab:scale}
\centering\footnotesize\setlength{\tabcolsep}{4pt}
\begin{tabular}{llrr}
\toprule Turbines & Method & Mean inspection priority & Unseen energy exceedance \\\midrule
12 & Greedy insertion & 45.929 & 1.64\% \\
12 & Feasible local improvement & 47.507 & 3.13\% \\
25 & Greedy insertion & 76.497 & 1.00\% \\
25 & Feasible local improvement & 77.690 & 0.69\% \\
50 & Greedy insertion & 108.205 & 2.00\% \\
50 & Feasible local improvement & 109.547 & 2.53\% \\\bottomrule
\end{tabular}
\end{table}
{Mean reward improvement is modest at all three sizes, and the held-out exceedance rate does not improve uniformly. Table~\ref{tab:scale} summarizes paired instances; individual wind draws are used to estimate each route's exceedance frequency rather than as independent experimental units. Figure~\ref{fig:diagnostics} reports paired reward gains and the direction of each instance-level risk change. The count-based scenario constraint remains a finite-sample screen, not a distribution-free assurance that operational violation probability is below 10\%. The scale-dependent outcomes are summarized using the paired experimental design described above.}
{A compact coefficient sensitivity check reran feasible local improvement for 15 independently seeded 12-turbine instances, changing $\alpha$ jointly in planning and held-out evaluation while keeping $B=20$, all coordinates, wind draws, and rewards fixed. At $\alpha=0.12,0.24,0.36$, mean priority was 49.43, 47.51, and 45.68, and held-out exceedance frequency was 0.00\%, 3.13\%, and 0.16\%, respectively. This is a model-assumption stress test, not an out-of-model validation: wind sensitivity materially affects reward, and violation rates are not monotonic because the planner adapts route selection. The reported averages summarize the coefficient sensitivity across the 15 instances.}

\subsubsection{Physically dimensioned power sensitivity and limits}
{A dimensioned rotary-wing relation tests model-form plausibility without claiming flight validation.}
The normalized headwind correction in Eq.~(\ref{eq:leg}) is not a calibrated propulsion model. As an independent plausibility and model-form check, we implemented the established steady-level-flight rotary-wing power relation of Zeng, Xu and Zhang~\citeyearpar{zeng2019}:
\begin{equation}
\begin{split}
P(v)={}&P_0\left(1+\frac{3v^2}{U_{\rm tip}^2}\right)
+P_i\left(\sqrt{1+\frac{v^4}{4v_0^4}}-\frac{v^2}{2v_0^2}\right)^{1/2}\\
&+\frac{1}{2}d_0\rho s A v^3.
\end{split}
\label{eq:phys}
\end{equation}
{For each horizontal leg we prescribe 10\,m/s ground speed and compute airspeed as $v=\|10u_{ij}-w\|$, where $w$ is interpreted as the horizontal air-mass velocity in the same Cartesian frame; flight duration is leg length divided by 10\,m/s. One coordinate unit is mapped to 100\,m and inspection hover to 30\,s per visited turbine. The parameter vector $(P_0,P_i,U_{\rm tip},v_0,d_0,\rho,s,A)=(79.86,88.63,120,4.03,0.6,1.225,0.05,0.503)$ uses illustrative literature-scale SI values, not measurements from the simulated aircraft. At wind scale 1, the dimensionless wind magnitudes $[0.4,1]$ are mapped to 2.4--6\,m/s; scales 0.5 and 1.5 multiply that range while holding the selected routes fixed. The across-instance mean coefficient of variation of predicted sortie energy is 0.17\%, 0.64\%, and 1.26\%, respectively. These small variations characterize only this prescribed regime and do \emph{not} validate Eq.~(\ref{eq:leg}) or establish mission safety. Constant-altitude steady flight and fixed hover omit rotor transients, gusts, maneuvering, vertical blade inspection, battery degradation, reserve policies, and control responses. No flight telemetry is used; this is a model-form sensitivity calculation, not empirical energy validation. The reported coefficients of variation summarize the predicted energy response across the prescribed wind scales.}
\section{Discussion and Conclusions}
The preceding experiments establish performance trends under the specified synthetic assumptions, but they do not by themselves demonstrate field reliability. This final section relates the findings to recent autonomous-inspection research, identifies limitations that affect deployment, and summarizes the supported conclusions and next steps.
\subsection{Positioning and limitations}
{We relate the evidence to existing inspection research and delineate what it does not establish.}
{Huang and Wang~\citeyearpar{huangwang2024} investigated total inspection energy with a routing formulation; Huang and Wang~\citeyearpar{huang2024} studied comprehensively assisted drone inspection, while Fontenla-Carrera et al.~\citeyearpar{fontenla2025} and Ismail et al.~\citeyearpar{ismail2025} addressed vessel--UAV coordination and scheduling. Xu et al.~\citeyearpar{xu2025} proposed OPTION-A*-DQN for offshore UAV path planning. Accordingly, neither wind-aware routing nor autonomous wind-farm inspection is claimed as new. The contribution tested here is narrower: explicitly formulated selective priority-versus-energy planning with explicit held-out exceedance statistics, an objective-aligned small-instance exact reference, and a larger-instance feasible-improvement study. Methodologically, the exploratory interpolated-quantile screen and the count-based sampled exceedance constraint are distinct finite-sample devices; neither supplies a distribution-free operational guarantee. The research question concerns supervisory mission selection, not flight control or real-time obstacle avoidance. The strongest evidence is near-optimal reward in the objective-aligned six-turbine benchmark and modest reward improvement at larger synthetic sizes. Practical reliability still requires measured propulsion power, telemetry-derived wind and speed, representative blade-inspection profiles, reserve margins, and external field cases.}
\subsection{Updating priorities from mission history}\label{sec:priority-history}
The priority weights $r_i$ are exogenous synthetic inputs in all reported experiments; they are neither learned from inspection outcomes nor interpreted as calibrated failure probabilities. In a later operational study, prior missions could supply image-based condition assessments, detected defect trajectories, inspection age, and verified maintenance outcomes to inform the next cycle's priority estimates. Introducing such estimates would require sensor-quality checks, expert-labeled ground truth, temporally separated and site-separated validation, uncertainty calibration, drift monitoring, and assessment of the consequences of false negatives and missed inspections. Priorities derived from observations would also have to be evaluated for selection bias, since turbines not visited have less up-to-date information. No adaptive-priority results are claimed in this paper.
\subsection{Learning-assisted extensions with explicit safety screening}\label{sec:learning-extensions}
Historical mission outcomes could support forecast-error models, candidate-route ranking, or learned proposals for insertion and neighborhood moves. Such models would be proposal mechanisms rather than replacements for the energy constraint: every candidate route would still be checked against the explicit sampled energy screen and operational reserve rules before acceptance, while the lower-level flight safety controller would independently enforce vehicle and environmental safeguards. A suitable evaluation would compare learning-assisted and non-learning planners on chronologically held-out missions, include weather shifts and degraded sensing, and report infeasible-proposal rejection, out-of-sample exceedance, and inspection value. No learning-based planner, reserve-policy implementation, or operational safety certification is included in the present study.

\subsection{Conclusions}
{We close with the experimentally supported contribution and the requirements for field validation.}
{This study examined selective single-UAV inspection under synthetic wind-dependent energy uncertainty using two related finite-sample screening formulations. In the exploratory 12-turbine experiment, the interpolated-quantile, energy-penalized planner showed a 1.7\% held-out exceedance frequency versus 44.2\% and 59.9\% for calm-wind ablations, with mean priority 57.24 versus 61.04; this establishes a benchmark-specific trade-off, not a safety guarantee. The earlier exact comparison with mismatched objectives is retained only as exploratory context. In the objective-aligned 12-instance six-turbine benchmark, count-constrained feasible VND achieved 99.23\% of the exact MILP mean priority reward. Its paired reward-difference interval touched zero, and the paired held-out exceedance-difference interval included zero, so the evidence supports near-optimal small-instance reward but not statistically established risk superiority. Across 45 larger synthetic instances, feasible local improvement produced modest reward gains and non-uniform changes in exceedance frequency. The dimensional rotor-power calculation and coefficient stress test are sensitivity checks rather than validation. Future work should calibrate battery and propulsion models, use site-representative wind data, pre-specify larger statistical evaluations, incorporate operational reserve and receding-horizon policies, and validate with hardware-in-the-loop and field data before practical safety claims are made. Additional directions include history-informed priorities and learning-assisted move proposals, subject to unchanged explicit feasibility screening and an independent safety controller. A sequential extension would update the state after each inspection or forecast refresh: remaining battery energy, current UAV position, completed tasks, revised turbine priorities, and the latest wind-scenario ensemble. The decision would select a new feasible visit order (or return to base), reserving sufficient energy for return under the updated scenarios. Re-optimization would occur at discrete decision times; neither closed-loop control nor this adaptive policy was evaluated in the present study. Furthermore, extending the proposed framework to time-varying inspection priorities and wind conditions would require adaptive mission replanning. Progressive optimization approaches, which integrate iterative optimization into system operation \citep{jalaeian1}, could provide a methodological basis for investigating such extensions while maintaining energy-feasibility constraints.
Another promising direction is to incorporate learning-based decision-making that exploits information collected during previous inspection missions. In this context, interpretable reinforcement learning with segmented experience replay \citep{jalaeian2} could be investigated to improve experience utilization and support adaptive inspection policies under uncertain environmental conditions.}

\subsubsection*{Data and code availability}
All observations are simulated. The manuscript describes the mathematical formulations, synthetic experimental settings, feasibility checks, and evaluation metrics, and presents the aggregated numerical results in the tables and figures. No separate computational reproducibility package or raw simulation outputs are included in the present manuscript package. There are no proprietary turbine or operational datasets underlying this study.

\subsubsection*{Funding}
This research received no external funding.

\subsubsection*{Conflicts of interest}
The authors declare that they have no conflicts of interest.

\subsubsection*{Author contributions}
Both authors contributed equally to this work. Khatere Ghorbani-Moghadam contributed to mathematical modeling and analysis of results. Roya Khalili-Amirabadi contributed to analysis of results and manuscript writing. Both authors reviewed and approved the final manuscript.
